\documentclass[lineno]{jfm}
\usepackage{xcolor}
\usepackage{graphicx}
\usepackage{newtxtext}
\usepackage{newtxmath}
\usepackage{natbib}
\usepackage{hyperref}
\usepackage{multirow}
\hypersetup{
    colorlinks = true,
    urlcolor   = blue,
    citecolor  = blue,
}

\usepackage[utf8]{inputenc}
\newcommand{\RomanNumeralCaps}[1]
\linenumbers

\title{Hydrodynamic effects of fin morphology, kinematics and ground proximity in ray-inspired propulsion}

\author{Leo Liu\aff{1}
  \corresp{\email{yl2sqx@virginia.edu}},
  Yuanhang Zhu\aff{1,2}, Zihao Huang\aff{1}, Haibo Dong\aff{1},
 \and Daniel Quinn\aff{1} \corresp{\email{danquinn@virginia.edu}}}

\affiliation{\aff{1}Department of Mechanical and Aerospace Engineering,
University of Virginia, Charlottesville, VA 22904, USA
\aff{2}Department of Mechanical Engineering, University of California,
Riverside, CA 92521, USA}

\begin{document}

\maketitle

\begin{abstract}

The planform and kinematics of batoid pectoral fins vary systematically with distance from the seabed: benthic (near-bottom) species undulate wide, rounded fins, whereas pelagic species oscillate narrow, triangular fins. Whether this pattern reflects hydrodynamic optimization remains unclear. We examine the coupled effects of fin morphology, kinematics, and ground proximity using a modular ray-inspired robot that generates either oscillatory (low wavenumber) or undulatory (high wavenumber) motions with rectangular, elliptical, and triangular planforms. Direct measurements of time-resolved forces and mechanical power isolate each parameter's contribution to thrust, lift, and propulsive efficiency. Complementary immersed-boundary-method-based flow simulations at matched kinematics reveal that unsteady three-dimensional pressure fields invariably induce a net suction towards the ground plane, while stereoscopic particle-image velocimetry exposes two distinct wake topologies: a bifurcating vortex system shed by elliptical and triangular fins and an off-axis vortex pair produced by rectangular fins. These wake differences collapse onto a scaling that combines the local (spanwise-varying) wavenumber and Strouhal number, providing a unified interpretation of the disparate performance trends. The results demonstrate that the morphology-kinematics coupling, mediated by the ground effect, governs the propulsive advantage of stingray-like swimmers. The findings offer quantitative guidelines for both biological inference and the design of benthic robotic vehicles.
\end{abstract}



\section{Introduction}

Batoid fish (skates and rays) exhibit a remarkable diversity of pectoral fin morphologies and locomotor strategies that have evolved over millions of years. A defining feature of their propulsion is the use of large, flexible pectoral fins that generate lift-based thrust through either undulatory or oscillatory motions. In this study, we examine how three key factors---fin morphology (planform), kinematics (wavenumber and frequency), and ground proximity---interact to determine hydrodynamic performance.

From a biological perspective, strong correlations exist between habitat and swimming kinematics. Most batoids are benthic (bottom-dwelling), operating in close proximity to the seabed, whereas a smaller subset, including manta rays and cownose rays, are pelagic swimmers. These ecological distinctions are accompanied by different kinematic strategies: benthic species typically employ undulatory (rajiform) motions, characterized by multiple travelling waves along the fin, while pelagic species favour oscillatory (mobuliform) motions, with less than one wave present at any instant \citep{rosenberger2001pectoral,Rosenberge2000raysbio,schaefer2005batoid,lauderraysbio,webb1994biology}. 
Intermediate ``semi-oscillatory'' regimes have also been identified (\textit{rajiform}), though here we adopt a simplified binary classification based on wavenumber. Prior studies further indicate that higher-wavenumber (undulatory) swimmers tend to operate at higher fin-beat frequencies \citep{heine1992mechanics,rosenberger2001pectoral},  and that performance depends sensitively on additional kinematic features such as tip deflection and fin asymmetry \citep{Sumikawa2022rayasymmetry,Menzer2022pectoralfin,Chen2021pectoralkinematics,blevins2012rajiform}.

The role of ground proximity in aquatic propulsion has been studied extensively in simplified systems, particularly for rigid and flexible hydrofoils. For rigid oscillating hydrofoils, proximity to a solid boundary often enhances thrust production \citep{quinn2014unsteady,zhong2021aspect,liu2022fine,Mivehchi2016neargroundthrust}, while lift can vary in sign depending on the distance to the ground, occasionally leading to equilibrium hovering heights \citep{kurt2019swimming,liu2022fine,zhong2021aspect}. Flexible hydrofoils and fins introduce additional complexity, as deformation and fluid--structure interactions modify both kinematics and force production \citep{fernandez2015large,park2017hydrodynamics}. Reported trends are mixed: some studies show thrust enhancement near the ground for both oscillatory and undulatory motions \citep{fernandez2015large,park2017hydrodynamics,ryu2016efficiency,tang2016self, ren2022amplitude,Xie2020suctionlift}, whereas others report gains only under specific conditions, such as resonance \citep{quinn2014flexible} or even thrust reduction in certain undulatory regimes \citep{sierra2018thrustpenalty}. In contrast, most studies consistently report negative (downward) lift for flexible propulsors near the ground, with limited evidence of equilibrium states \citep{zhu2025wavenumber,shi2021ground,ren2022amplitude, kim2018suctionlift,Xie2020suctionlift,Dutta2025suctionlift}, although exceptions exist depending on bending rigidity and operating conditions \citep{dai2016self}. Differences in geometry, parameter space, and modelling assumptions across these studies make it difficult to isolate the role of locomotor wavenumber in near-ground propulsion.

Morphology provides a third, less understood dimension of batoid locomotion. Observational studies indicate that benthic, undulating species tend to have rounded or diamond-shaped pectoral fins, whereas pelagic, oscillating species more commonly exhibit triangular planforms \citep{rosenberger2001pectoral,Rosenberge2000raysbio,schaefer2005batoid,lauderraysbio}. While the hydrodynamic effects of fin and body morphology have been studied extensively in non-batoid swimmers---including pectoral fins \citep{Schakmann2023pectorfin,Westneat2005pectoralfin}, dorsal fins \citep{Zhong2019dorsalfin,Drucker2006dorsalfin}, caudal fins \citep{krishnadas2018analysis,Matta2019caudalfin,matta2020caudalfin,Vanburen2017caudalfin,King2023caudalfin}, and body shapes \citep{Tytell2010bodyshape,Hoover2020bodyshape}---comparatively little is known about the hydrodynamic role of batoid fin planform. A key limitation is experimental: oscillatory and undulatory motions are typically realized using different actuation mechanisms, leading most robotic and experimental platforms to study only specific morphology--kinematics pairings, such as triangular or rectangular fins in oscillation \citep{Qing2024spontaneous,Liu2022mantarobot,Zhou2012rayrobot,zhou2010better,clark2006thrust,dewey2012relationship} or elliptical/rectangular fins in undulation \citep{Li2021design,Liu2018undulatoryrobot,xia2023design,sfakiotakis2016steering,curet2011mechanical,ikeda2014pectoral,zhang2012parametric}. As a result, the coupled effects of morphology, kinematics, and ground proximity remain largely unexplored.

The objective of this study is to isolate and quantify these coupled effects. Specifically, we address two questions: (i) how do fin wavenumber, frequency, and ground proximity influence hydrodynamic performance and wake structure, and (ii) how are these effects modulated by fin planform? To this end, we employ a ray-inspired robotic platform capable of prescribing both oscillatory and undulatory kinematics across multiple bio-inspired planforms and varying distances from a solid boundary. This configuration enables systematic variation of morphology, kinematics, and ground proximity within a single experimental framework.
We report direct measurements of thrust, lift, and power consumption, complemented by three-dimensional viscous flow simulations and stereoscopic particle image velocimetry (SPIV) to resolve the associated pressure fields and vortex dynamics. By linking wake topology and force production to local wavenumber and Strouhal number, we identify hydrodynamic mechanisms underlying performance variations. The results provide a mechanistic interpretation of observed biological correlations between fin morphology, kinematics, and habitat, and offer design insights for bio-inspired propulsion systems operating in ground effect.

\section{Methods}\label{sec:methods}
\subsection{Ray-inspired robotic platform and fin}
\begin{figure}
  \centerline{\includegraphics[width=1\textwidth]{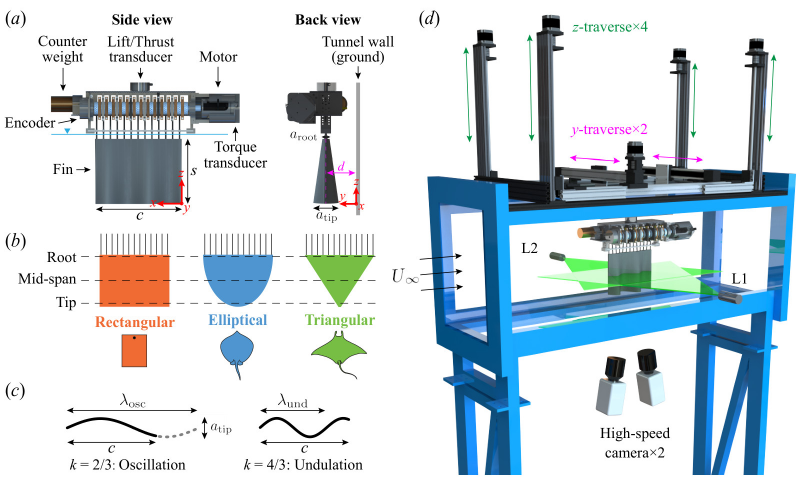}}
  \caption{{\bf Experimental setup.} (\textit{a}) Side/back view of the batoid-inspired robotic platform; (\textit{b}) The three fin planforms (Note: real fins are matte black). Avatars and labelled $z$-values (Root, Mid-span, Tip) correspond to later figures; (\textit{c}) Oscillatory vs.~undulatory motion fin tip deflection at a specific time instance, with $k=c/\lambda$; (\textit{d}) Robotic platform suspended in the water channel, showing the $z\text{-}y$ traverse system, continuous laser sheets (L1, L2), and high-speed cameras.}
\label{fig:experimental setup}
\end{figure}

We used a stingray-inspired robotic platform (figure~\ref{fig:experimental setup}(\textit{a})) that can vary pitching frequency and amplitude, wavenumber (oscillation and undulation), and fin planform (rectangular, elliptical, and triangular). Mechanical details of this platform with a \emph{rectangular} fin are presented in a previous conference publication \citep{ZhongIROS2022}. We provide a brief overview of the platform, some design improvements, and a new modification: \emph{elliptical} and \emph{triangular} fins.

The rectangular, elliptical, and triangular fins share the same root-chord $c=0.28\, \mathrm{m}$,  span $s=0.19\,\mathrm{m}$, and thickness $\Delta = 0.0095\,\mathrm{m}$. However, their different planforms result in different projected surface areas: $A_\mathrm{rect} = 0.051\,\mathrm{m^2}$, $A_\mathrm{ellip} = 0.040\,\mathrm{m^2}$, and $A_\mathrm{tri} = 0.023\,\mathrm{m^2}$ (figure~\ref{fig:experimental setup}(\textit{b})). These dimensions yield aspect ratios ($s^2/A$) of 0.71, 0.90, and 1.41 for the rectangular, elliptical, and triangular fins, respectively. The leading and trailing edges of the fins are rounded with a radius of curvature equal to half the thickness of the fin. To avoid an overly flexible fin tip, the triangular fin tip also has the same radius of curvature ($\Delta/2$).

The fins are moulded with a silicone rubber mixture (50\% Ecoflex 00-10 and 50\% Ecoflex 00-30) and dyed black with gel colouring to reduce reflections. In each fin, 13 embedded garolite rods ($0.0048\,\mathrm{m}$ in diameter) serve as spines that impose the prescribed motions. These spines are trimmed to fit the elliptical and triangular fins. To bond the spines to the fin, we dipped them in a wood finish and sealer (Zinsser Bulls Eye Shellac) before embedding them in the silicone rubber. We found that this bonding strategy outperformed the porous sleeve attachments used by \cite{ZhongIROS2022}. When attached to the cam train of the robotic platform, the spines fold the fin root into a variable-amplitude 3D sine wave. The amplitude of this wave grows linearly from the root to the tip of the fin, leading to lateral deflections that vary over time ($y$) of the fin equal to

\begin{equation}
    y(x,z,k,t) = \frac{1}{2}\left[a_{\mathrm{root}}+\left(1-\frac{z}{s}\right)(a_{\mathrm{tip}}-a_{\mathrm{root}})\right]\sin\left(2\pi \left(\frac{k}{c}x-ft\right)\right),
    \label{wave}
\end{equation}

\noindent where  $t$ is time, $x,y,z$ are the streamwise, lateral, and vertical coordinates, $f$ is the prescribed frequency, $a_{\mathrm{root}}$ and $a_{\mathrm{tip}}$ are the peak-to-peak wave amplitudes at the root and tip of the fin, and $k$ is the prescribed wavenumber. The spatial coordinates are defined such that $x=0$ is at the trailing edge of the fin, $y=0$ is at the ground, and $z=0$ is at the fin tip (figure~\ref{fig:experimental setup}(\textit{a})). The frequency was set by the geared motor (DJI M3508) that drove the cam train (0 to 4.5 Hz in increments of 0.25 Hz). The amplitudes were set by the pivot points of the spines: $a_{\mathrm{root}}=0.0066 \,\mathrm{m}$ and $a_{\mathrm{tip}}=0.056 \,\mathrm{m}$. Our frequency range and  oscillation amplitude are comparable to those of real batoids \citep{rosenberger2001pectoral,Floryanswimming,Rosenberge2000raysbio,lauderraysbio}. The wavenumber was prescribed via the phase offset between each cam and ranged from oscillation ($k<1$) to undulation ($k>1$). The wavenumber was defined based on its value at the fin root, i.e.~$k\equiv c/\lambda$, where $\lambda$ is the wavelength imposed at the root.  We considered two wavenumbers, $k=2/3$ (oscillation) and $4/3$ (undulation), which fall within a typical range of real batoids ($0.4<k<1.4$) \citep{rosenberger2001pectoral}. For both oscillatory and undulatory motions, the frequency tests started at $0.25\,\text{Hz}$ with a uniform frequency increment of $0.25\,\text{Hz}$. Due to limitations of the force transducer, oscillatory motions were capped at lower frequencies: $f=2.75\,\mathrm{Hz}$ for $k=2/3$ versus $f=4.5\,\mathrm{Hz}$ for $k=4/3$.

\subsection{Water channel force and power experiments}\label{sec:water tunnel}

The robotic platform was attached to a motorized $x,y,z$-traverse system that sat on top of a recirculating water channel (Rolling Hills 1520, test section: $\mathrm{width} \times \mathrm{height} \times \mathrm{length} = 0.38 \times 0.45 \times 1.52$ m). The $z$-traverse raised/lowered the fin and kept its root $0.01\,\mathrm{m}$ below the free surface during performance tests. A horizontal baffle plate (not shown) was installed at the water level to reduce surface waves. The free-stream velocity of the channel was held constant at $U_{\infty}=0.15~\mathrm{m~s^{-1}}$, monitored by an ultrasonic flow meter (Dynasonics TFXB). This velocity led to a root-chord-based Reynolds number $Re=\rho U_{\infty} c/\mu = 40~500$ for all three fin planforms, where $\rho$ and $\mu$ are water density and dynamic viscosity, respectively. 

In addition to the fin planform (rectangular, elliptical, and triangular) and wavenumber ($k=2/3$, oscillatory; $k=4/3$, undulatory), we also varied the ground proximity $d$. We defined ground proximity as the distance between the centre axis of the silicone fin and the sidewall of the water channel. Ground proximity was controlled by two parallel lateral $y$-traverses, ranging from $d/c=0.28$ (near-ground) to 0.71 (mid-channel position). The lower bound on proximity was required to prevent the fin tip from contacting the side wall. We used $d/c$ increments of 0.0185 ($0.005\,\mathrm{m}$) near the ground ($d/c<0.37$), 0.037 ($0.01\,\mathrm{m}$) in an intermediate region ($d/c<0.55$), and 0.077 ($0.02\,\mathrm{m}$) farther from the ground ($d/c>0.55$). More detailed information on ground proximity can be found in table~\ref{table:St-d/c table}.
 
To measure the forces and torques on the fin, we used two six-axis force/torque transducers (ATI Mini40 IP65). A transducer (Calibration: SI-40-2) was mounted on the top of the robotic platform to measure lift $L$ and thrust $T$. The other transducer (Calibration: SI-20-1) was mounted on the base of the motor housing to measure the motor output torque $\tau$. To balance the weight of the motor and extend the measurement range of the transducers, we attached a brass counterweight to the opposite corner of the robotic frame. An absolute encoder (US Digital A2K 4096 CPR) was attached to the end of the cam train shaft to measure the angular position $\theta$ of the motor. The motor's output power can be calculated as $P=\tau \dot{\theta}$.

To exclude frictional and internal stress-induced power, we subtracted power measurements conducted in air from those conducted in water, so the reported power represents power input to the fluid. To reduce the effects of alignment bias and sensor drift, we measured forces at each ground proximity with the channel turned off, both before and after collecting the full data set. Linear drift was assumed, and the interpolated bias forces were subtracted to zero out the measurements. To reduce the effects of non-uniformity in the channel, we assumed that the time-averaged lift was zero in the middle of the water channel and thus subtracted its value there from all other lift measurements. To reduce experimental uncertainties, each set of parameters was repeated 4 times. 

\begin{table}
\begin{center}
\def~{\hphantom{0}}
\begin{tabular}{ccccccc}
\multicolumn{3}{c}{$d/c$}  &  & \multicolumn{3}{c}{$St$ $(f)$} \\ \cline{1-3} \cline{5-7}\\[-1em]
Near~ & Intermediate & ~Far  & ~~~~  & Low            & Intermediate   & High           \\[3pt]
0.28~ & ~0.41~       & ~0.63 & ~~~~ & 0.05 (0.25 Hz) &~~ 0.23 (1.25 Hz)~~ & 0.42 (2.25 Hz) \\[1pt]
0.30~ & ~0.45~       & ~0.71 & ~~~~ & 0.09 (0.5 Hz)  &~~ 0.28 (1.5 Hz) ~~ & 0.47 (2.5 Hz)  \\[1pt]
0.32~ & ~0.49~       &       &        & 0.14 (0.75 Hz) &~~ 0.33 (1.75 Hz)~~ & 0.52 (2.75 Hz) \\[1pt]
0.34~ & ~0.52~       &       &        & 0.19 (1 Hz)    &~~ 0.38 (2 Hz)   ~~ & 0.56 (3 Hz)    \\[1pt]
0.36~ & ~0.56~       &       &        &                &                & 0.61 (3.25 Hz) \\[1pt]
0.38~ &              &       &        &                &                & 0.66 (3.5 Hz)  \\[1pt]
      &              &       &        &                &                & 0.71 (3.75 Hz)  \\[1pt]
      &              &       &        &                &                & 0.75 (4 Hz)    \\[1pt]
      &              &       &        &                &                & 0.80 (4.25 Hz)  \\[1pt]
      &              &       &        &                &                & 0.85 (4.5 Hz) 
\end{tabular}
  \caption{{\bf Tested ranges of ground proximity and Strouhal number}. While the ground proximity follows a non-uniform grid with a coarser increment size as ground proximity increases, Strouhal number follows a uniform increment of $0.25\,\text{Hz}$ ($\Delta St=0.047$). Note that due to force transducer measurement limitation, oscillation motion achieved up to $2.75 \,\text{Hz}$ and undulation up to $4.5 \,\text{Hz}$.}
  \label{table:St-d/c table}
  \end{center}
\end{table}

We will report the frequency using the dimensionless Strouhal number $St\equiv\frac{1}{2}fa_\mathrm{tip}/U_{\infty}$. Note that we use half of the tip-to-tip amplitude ($a_\mathrm{tip}/2$) as the characteristic amplitude, following others before us \citep{clark2006thrust,shi2021ground,dewey2012relationship}. The Strouhal number ranged from $0.05-0.52$ for $k=2/3$ and $0.05-0.85$ for $k=4/3$ with an increment of $0.047$ (equivalent to a frequency increment of $0.25\,\text{Hz}$). We define ``low'', ``intermediate'', and ``high'' Strouhal number ranges based on the Strouhal number band of $0.2$-$0.4$ associated with high propulsive efficiency in lift-based propulsion \citep{Taylor2003flying} (table~\ref{table:St-d/c table}). We will report lift, thrust, and power as time-averaged non-dimensional coefficients normalized using the dynamic pressure:
\begin{equation}
    \overline{C}_\mathrm{L} = \frac{\overline{L}}{0.5 \rho U_{\infty}^2 A_{\mathrm{fin}}},
    ~~~\overline{C}_\mathrm{T} = \frac{\overline{T}}{0.5 \rho U_{\infty}^2 A_{\mathrm{fin}}},
        ~~~\overline{C}_\mathrm{P} = \frac{\overline{P}-\overline{P}_{\mathrm{air}}}{0.5 \rho U_{\infty}^3 A_{\mathrm{fin}}},
\end{equation}

\noindent where $A_{\mathrm{fin}}$ is the projected planform area of the fin and overbars denote the time-averages. Time averages were computed over 100 oscillation cycles, 25 from each of the 4 trials; phase averages used the same 100 cycles with 40 phases per cycle. We also calculated the Froude efficiency, defined as the ratio of the useful power output (net thrust generation) to the power input to the fluid (motor power consumption).
\begin{equation}
    \overline{\eta}=\frac{\overline{T}\,U_{\infty}}{\overline{P}}=\frac{\overline{C}_\mathrm{T}}{\overline{C}_\mathrm{P}}
\end{equation}

\noindent For all parameters reported, we used the standard deviation, $\sigma$, for error bars in our figures, with $\eta$ errors based on standard error propagation formula.

\subsection{Three-dimensional stereoscopic particle image velocimetry}\label{sec:3D PIV}

To better understand our force measurements, we captured the three-dimensional (3D) velocity field around the fin using multi-layer stereoscopic particle image velocimetry (SPIV). This technique has been used and validated to measure 3D flow structures in unsteady wake flows \citep{king2018experimental,zhong2021aspect,zhu2023flow}. We chose to conduct SPIV on undulatory motions at high frequencies near the ground ($k=4/3$, $St=0.85$, $d/c=0.28$) for all three fin planforms. We chose undulatory cases because previous work by \citet{zhu2025wavenumber,dewey2012relationship} considered oscillatory versus undulatory wakes,  with the primary differences being stronger, less evenly spaced, wider vortex streets in oscillatory wakes. We chose high-frequency near-ground cases because the differences between thrust and lift were more pronounced under those conditions.

During SPIV experiments, the flow was seeded with neutrally buoyant, silver-coated ceramic particles ($50\,\mathrm{\mu m}$ diameter, Potters Industries) and illuminated by two horizontal laser sheets from opposite directions to reduce shadows (figure~\ref{fig:experimental setup}(\textit{d})). The laser sheets came from continuous wave lasers ($532\,\mathrm{nm}$, $5\,\mathrm{W}$ Raypower MGL-W-532 and $10\,\mathrm{W}$ CNI MGL-W-532A) with sheet optics. Only the overlapping laser region was used for the SPIV analysis. We used two high-speed cameras (Phantom SpeedSense M341, $2560\times1600$ pixels) with $50\,\mathrm{mm}$ lenses (Zeiss) to capture image pairs at $120\,\mathrm{Hz}$. These cameras were equipped with Scheimpflug adaptors (Dantec Dynamics) and placed under the channel at an angle to resolve out-of-plane ($z$-)velocity components.

The recorded image pairs were analysed in Dantec Dynamic Studio (v6.9), where an adaptive PIV algorithm (minimum interrogation window $32\times32$ pixels, maximum interrogation window $64\times64$ pixels) calculated the two-dimensional three-component (2D3C) velocity vectors. At each spanwise location, we took 750 consecutive image pairs for each camera, then averaged groups of velocity fields corresponding to the same phase. To vary the spanwise location, we used four synchronized $z$-traverses (figure~\ref{fig:experimental setup}(\textit{d})) to move the fin upward with a step size of $0.01\,\mathrm{m}$. In total, 23 layers of 2D3C velocity vector fields are obtained to construct a $1.93\times1.21\times0.81c ~(x\times y\times z)$ volume of 3D3C velocity vectors, where the first 19 layers cover the entire fin and the remaining 4 layers show a small region underneath the fin. Each time the setup moved, water was added to the channel to keep the fin submerged at the same level. A MATLAB function \emph{ssim} was used to identify the similarity between the high-speed camera images to synchronize the fin motion within each layer and across layers.

\subsection{Three-dimensional viscous simulations}\label{sec:simulations}

\begin{figure}
  \centerline{\includegraphics[width=0.85\textwidth]{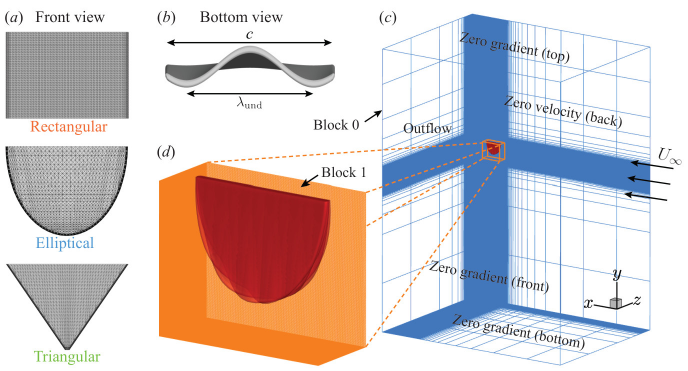}}
  \caption{{\bf Simulation setup.}
  (\textit{a}) Side view of fin geometries and meshing; (\textit{b}) Bottom view of the rectangular fin; (\textit{c}) Computational domain and boundary conditions; (\textit{d}) Local mesh refinement block.}
\label{fig:simulation setup}
\end{figure}

We conducted three-dimensional simulations with viscous effects included to compare with and validate our experimental results. In the simulations, the fin geometries are digitized to approximate the experimental setup (figure~\ref{fig:simulation setup}(\textit{a,b})), so that the fins share the same root and tip amplitudes and projected surface area as the physical fins used in the SPIV experiments. The fin movement was governed by the same time-varying lateral displacement function as the experiments (equation~(\ref{wave})). To match our SPIV cases, we simulated rectangular, elliptical, and triangular fins undergoing high-frequency undulatory motions near the ground ($k=4/3$, $St=0.85$, $d/c=0.28$). 

The simulations are governed by the three-dimensional incompressible Navier--Stokes equations, written in indicial form as:
\begin{equation}
    \frac{\partial{u_{i}}}{\partial x_{i}} = 0
    \label{eq.incompressibility}
\end{equation}
\begin{equation}
    \frac{\partial u_{i}}{\partial t} + \frac{\partial u_{i}u_{j}}{\partial x_{j}} = -\frac{\partial p}{\partial x_{i}} +  \frac{1}{Re}  \frac{\partial^2 u_{i}}{\partial x_{j} \partial x_{j}}
    \label{eq.NS}
\end{equation}

\noindent where $u_{i}$ are the velocity components, $p$ is the pressure, and $Re$ is the root-chord-based Reynolds number. Equations~(\ref{eq.incompressibility}) and (\ref{eq.NS}) are discretized using a second-order central difference scheme in space and a fractional step method for time stepping. An immersed-boundary method is applied to handle the moving boundary of the undulating fin models, eliminating the need to remesh the fluid domain \citep{Mittal2008}. The convective terms are discretized using an Adams--Bashforth scheme, and the diffusion terms are treated using an implicit Crank--Nicolson scheme. This method has achieved successful simulations in bio-inspired undulatory propulsions \citep{Khalid2021undulation,Pan2024schooling,Guo2023fininteractions}, fish-like swimming \citep{Huang2024fin-fin,Liu2017vortexdynamics,Menzer2022pectoralfin}, and flapping propulsions \citep{Li2020vortexformation,Menzerhummingbird}. The computational cost is reduced by employing a tree-topological mesh refinement (TLMR) technique; more information can be found in works by \citet{Zhang2023localmesh}.

The size of the computational domain was $ 10.2 \times 12 \times 6.27\,c$, with $385 \times 289 \times 161 \,(17.9 \times 10^6)$ elements in block 0 (figure~\ref{fig:simulation setup}(\textit{c})), and a local mesh refinement block (block 1) resulted in $\Delta_{\mathrm{min}} = 0.00237 \,c $ with a total of $49.1 \times 10^6$ elements (figure~\ref{fig:simulation setup}(\textit{d})). Constant inflow and outflow boundary conditions were applied to the upstream and downstream boundaries, with the same scale magnitude as the experimental setup ($U_{\infty}=0.15 \,\mathrm{m\,s^{-1}}$). A no-slip (zero velocity) boundary condition was applied to the lower (ground side) boundary, and a zero-gradient boundary condition was applied at the upper boundary.

The purpose of our simulations was to corroborate the experimentally measured flow features and their dependence on the fin planform, and to explore time-varying pressure fields that were not captured experimentally. In experiments, the Reynolds number of the fin is around $4\times10^4$. With current computational capabilities, directly simulating the flow at such Reynolds numbers is a very challenging task. To address fundamental hydrodynamic mechanisms in undulatory swimming, previous studies employed different extents of Reynolds number reductions compared to those in experimental studies \citep{fish2016hydrodynamic,Liu2017vortexdynamics,kern2007simulations}, showing strong similarities with experimental results \citep{muller2001how,borazjani2012hydrodynamics}. There are also precedents showing that the major flow features of the wake structure and the corresponding force productions are consistent in a wide range of Reynolds numbers \citep{Liu2017vortexdynamics,zhang2023hydrodynamics,zhang2020specialization}. In order to understand the fundamental flow mechanisms, an abundance of studies have reduced the Reynolds number to the order of $10^3$ in viscous model simulations of undulatory propulsion \citep{borazjani2008numerical,borazjani2010on,Pan2024schooling,Guo2023fininteractions}. To test the predominant effects of the fin planform on vortex topology, and to balance accuracy and manageable computational cost, we chose a Reynolds number of $4\times10^3$ for our simulations. 

\section{Results}\label{sec:results and discussion}
\subsection{Thrust is highest for rectangular, oscillatory, near-ground fins at high frequencies}\label{sec:thrust}

\begin{figure}
  \centerline{\includegraphics[width=1\textwidth]{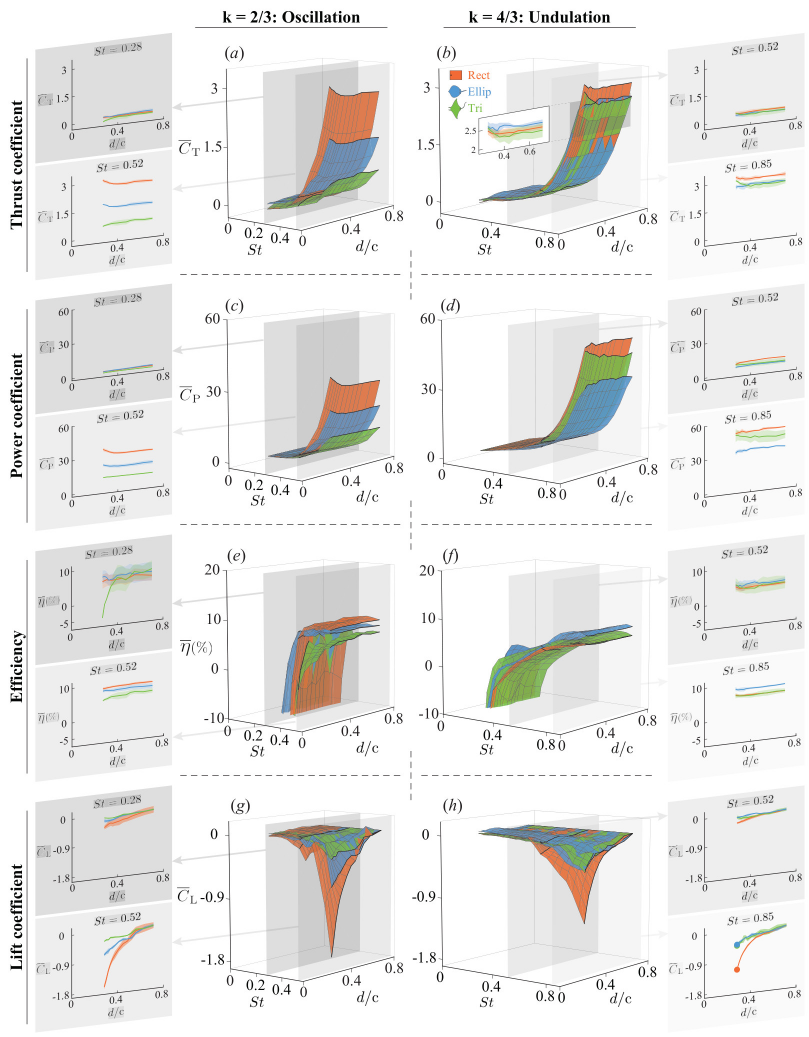}}
  \caption{{\bf Bulk performance metrics}. (\textit{a, b}) Time-averaged thrust coefficient, $\overline{C}_{\mathrm{T}}$, for oscillation ($k=2/3$) and undulation ($k=4/3$) as a function of normalized ground proximity, $d/c$, and Strouhal number, $St$; (\textit{c, d}) Time-averaged power coefficient, $\overline{C}_{\mathrm{P}}$; (\textit{e, f}) Propulsive efficiency, $\overline{\eta}$; (\textit{g, h}) Time-averaged lift coefficient, $\overline{C}_{\mathrm{L}}$. Insets: 2D data slices at $St=0.28$ and $0.52$ for oscillation and $St=0.52$ and $0.85$ for undulation. Solid circles indicate the locations of SPIV and simulation cases.
  }
\label{fig:forcepowereff}
\end{figure}

Figures~\ref{fig:forcepowereff}(\textit{a,b}) show that thrust production was affected by all variables tested: Strouhal number, wavenumber, planform, and ground proximity. Thrust coefficient increased with Strouhal number, roughly in line with the $C_\mathrm{T}\sim St^2$ scaling expected from unsteady airfoil theory \citep{garrick1937propulsion}. We will focus our discussion on the other three variables: first on the effect of wavenumber, then on the effect of fin planform, and lastly on the effect of ground proximity in combination with wavenumber and planform. 

Wavenumber had an inverse relationship with thrust, i.e., oscillation tended to produce more thrust than undulation. This result is consistent with the ray-inspired robotic fin of \cite{clark2006thrust}. Although the thrust of the oscillatory and undulatory motions was affected similarly by $St$, the thrust of oscillatory motion was much higher than that of undulatory motion with other variables remaining constant. For example, for the rectangular fin at $St=0.52$, oscillatory motion generated roughly 6 times more thrust per unit area than undulation when averaged over all ground proximities (figure~\ref{fig:forcepowereff}(\textit{a,b})). This effect persists across all three planforms: with the elliptical fin, oscillation produced 4.5 times more thrust on average; with the triangular fin, the oscillation produced 1.8 times more thrust on average. 

The fin planform also affected thrust, especially at high Strouhal numbers. However, the effect of the planform was much more pronounced for oscillatory motions than for undulatory motions (figure~\ref{fig:forcepowereff}(\textit{a,b})). For oscillatory motions, the rectangular fin produced the most thrust, almost twice that of the elliptical fin per unit area and four times that of the triangular fin across all ground proximities. In contrast, the thrust curves nearly collapse in figure~\ref{fig:forcepowereff}(\textit{b}), showing that for undulatory swimming, the thrust coefficient is less affected by the fin planform and more by the Strouhal number and wavenumber. 

The effect of ground proximity on thrust varied across fin planforms and wavenumbers. First, we consider the oscillatory motion ($k=2/3$). In this case, rectangular and elliptical fins experienced a boost in thrust near the ground when $St>0.28$ (figure~\ref{fig:forcepowereff}(\textit{a})). At $St=0.52$, for example, the rectangular and elliptical fins produced $11.5\%$ and $13.5\%$ more thrust when oscillating near the ground ($d/c=0.28$) than when oscillating mid-channel ($d/c=0.71$). This phenomenon has been observed in several rigid-pitching-foil experiments \citep{quinn2014unsteady,zhong2021aspect,liu2022fine,Mivehchi2016neargroundthrust}. The ground affected the triangular fin differently. Not only was there no near-ground boost in thrust, but there was a slight drop in thrust when oscillating close to the ground at all Strouhal numbers tested. At $St=0.52$, the triangular fin produced $15.6\%$ less thrust when oscillating near the ground than when far from the ground. Note that these are relative differences ($\%\Delta C_{\text{T}}=(C_{\text{T,d/c=0.28}}-C_{\text{T,d/c=0.71}})/C_{\text{T,d/c=0.71}}$), so the absolute differences in thrust depend on the value far from the ground ($C_{\text{T,d/c=0.71}}$).

Next, we consider the effect of ground proximity on the thrust of undulatory motion ($k=4/3$). For undulatory motions, all three fin planforms experienced a boost in thrust when swimming at high Strouhal numbers near the ground. This thrust enhancement has been seen in other undulating foil experiments \citep{shi2021ground,ren2022amplitude,fernandez2015large,park2017hydrodynamics,ryu2016efficiency,tang2016self,Xie2020suctionlift}. The relative boost in thrust was lower than that of oscillatory motions. At $St=0.85$, rectangular and triangular fins produced $4.2\%$ and $11.9\%$ more thrust when undulating near the ground than when undulating mid-channel. Although there is no significant thrust enhancement for the elliptical fin at $St=0.85$, thrust enhancement was observed at other lower Strouhal numbers. For example, the elliptical fin experienced a $5.8\%$ increase in the thrust coefficient near the ground at $St=0.80$.

\subsection{Efficiency is primarily a function of Strouhal number with four notable exceptions} \label{subsec:efficiency}

At low Strouhal numbers, the thrust coefficient went negative (fins were drag-producing), while the power coefficient went to zero. At higher Strouhal numbers, the thrust coefficient increased more slowly than the power coefficient with Strouhal number. Together, these trends cause the efficiency ($\eta\equiv \overline{C}_\mathrm{T}/\overline{C}_\mathrm{P}$) to have a sharp rise followed by a plateau or a slow decline as Strouhal number increased (figure~\ref{fig:forcepowereff}(\textit{e,f})). Efficiency peaking at an intermediate Strouhal number is a classic phenomenon in thrust-producing hydrofoils \citep{anderson1998oscillating}, and indeed this trend is consistent with several previous batoid-inspired fins \citep{clark2006thrust} and flexible propulsors \citep{Moored2014efficiency,quinn2014flexible,ryu2016efficiency}. Within a given Strouhal number, power consumption generally scaled with thrust production, leading to a relatively constant efficiency across wavenumber, planform, and ground proximity (figure~\ref{fig:forcepowereff}(\textit{c-f})). However, there are a few notable exceptions that demonstrate condition-dependent efficiencies.

The first exception is that the undulating elliptical fin consumes less power compared to the rectangular and triangular fins, leading to higher efficiency. When undulating, the elliptical fin generated a comparable amount of thrust per unit area as the other fins, but at a cost of only $72\%$ and $75\%$ of the power required for the rectangular and triangular fins (averaged across all $St$ and $d/c$ values). The second exception is also caused by a non-proportional change in thrust and power coefficients but for the oscillating and undulating rectangular fin. The rectangular fin's thrust coefficient when oscillating at $St=0.52$ was similar to its thrust coefficient when undulating at $St=0.85$ (figure~\ref{fig:forcepowereff}(\textit{a,b})), but its power coefficient when oscillating was only $65\%$ of its power coefficient when undulating (figure~\ref{fig:forcepowereff}(\textit{c,d})). These two exceptions led to clear winners in terms of efficiency: when undulating, the elliptical fin tended to be more efficient than the rectangular and triangular fins; and the rectangular fin tended to be more efficient when oscillating than when undulating at high $St$. The high efficiency of the oscillating rectangular fin suggests that the most efficient morphology--kinematics combination may not be biologically relevant, as others have found in anguilliform motion \citep{vanrees2013optimal}. 

The third exception concerns differing peaks in the $St$-$\eta$ curves. For oscillatory motions, both the rectangular and elliptical fins achieved their peak efficiencies ($9.4\%$ and $8.1\%$) at $St=0.38$. The triangular fin achieved its peak efficiency ($8.1\%$) at a slightly lower Strouhal number, $St=0.28$. Beyond those peaks, the triangular fin showed the sharpest drop in efficiency: it lost $33\%$ of its efficiency as Strouhal number increased from $0.28$ to $0.33$ (figure~\ref{fig:forcepowereff}(\textit{e})), whereas the efficiency for the rectangular and elliptical fins dropped more slowly. For undulatory motions, the differences between planforms were less pronounced, but as before, the triangular fin showed a peak efficiency at a slightly lower Strouhal number: the rectangular fin peaked at $St=0.85$ ($\eta = 6.4\%$), the elliptical fin peaked at $St=0.80$ ($\eta=8.6\%$), and the triangular fin peaked at $St=0.75$ ($\eta=6.9\%$) (figure~\ref{fig:forcepowereff}(\textit{f})). In sum, the triangular fin tended to reach its peak efficiency at a lower Strouhal number than the other two planforms.

The fourth and final exception is the triangular fin oscillating near the ground. Because the near-ground oscillating triangular fin experienced a drop in thrust, it also experienced a drop in efficiency. For all other cases, the efficiency was unaffected by ground proximity, meaning that any boost in thrust coefficient was offset by a proportional cost in power coefficient. Prior work on near-ground hydrofoils has suggested that ground proximity has a minimal effect on propulsive efficiency \citep{quinn2014flexible,quinn2014unsteady,liu2022fine}. It appears that the oscillating triangular fin offers an exception to that pattern, because its efficiency decreases as it nears the ground.

\subsection{Triangular, undulatory fins produce the least negative time-averaged lift} \label{subsec:lift}

For all three fin planforms, across all conditions tested, the fins experienced only negative time-averaged lift (figure~\ref{fig:forcepowereff}(\textit{g,h})). Negative lift represents a suction force pulling the fin towards the ground. This consistently negative lift differs from what has been observed for rigid foils, where lift changes from being negative to positive, then back to negative, as the fin approaches the ground, resulting in stable and unstable equilibrium ground proximities \citep{zhong2021aspect,kurt2019swimming,han2023revealing,quinn2014unsteady,liu2022fine,Mivehchi2016neargroundthrust}. Because we only observed negative lift, we did not observe equilibrium proximities. Our results are more in line with prior simulations of flexible heaving foils \citep{dai2016self}, undulating foils \citep{Dutta2025suctionlift,Xie2020suctionlift,Baldwin2021thesis}, and undulating fins \citep{shi2021ground,ren2022amplitude,kim2018suctionlift}, where near-ground lift was always negative.

The suction force (negative lift) is especially pronounced near the ground and at high Strouhal numbers. It also has a clear dependence on wavenumber and planform: the suction force is weaker as the motion becomes more undulatory (weaker for $k=4/3$, stronger for $k=2/3$) and weaker as the planform becomes more tapered (weakest for the triangular fin, strongest for the rectangular fin) (figure~\ref{fig:forcepowereff}(\textit{g,h}), insets). For example, at the highest Strouhal number and closest ground proximity, the oscillating triangular fin produced $82\%$ less suction force than the oscillating rectangular fin ($35\%$ less for undulatory motions). The fact that undulatory fins produced smaller lift forces near the ground is consistent with \cite{quinn2014flexible}, where higher wavenumber panels produced smaller lift forces. The fact that more tapered fins produced smaller lift forces near the ground is consistent with \cite{zhong2021aspect}, where higher aspect-ratio rigid panels produced smaller lift forces (Note: their setup is rotated 90 degrees relative to the incoming flow, so by their definition of aspect ratio, lift \emph{decreases} with aspect ratio). In general, it seems that tapered undulatory fins produce smaller lift forces than non-tapered oscillatory fins near the ground.

The variation in suction force across planforms is the most novel result of our study. We therefore used our viscous simulations to help us understand the physical origins of the negative lift as it relates to planform. To that end, we simulated the rectangular, elliptical, and triangular fins at $St=0.85$ and $d/c=0.28$. As in the experiments, the suction force gets weaker as fin planform transitions from rectangular to elliptical to triangular (table~\ref{table:sim results}). In fact, in the simulated triangular fin, the lift coefficient actually became positive, more similar to its behaviour in rigid foil studies \citep{zhong2021aspect,kurt2019swimming,han2023revealing,quinn2014unsteady,liu2022fine,Mivehchi2016neargroundthrust}. Nevertheless, both simulations and experiments show that tapering the planform reduces the suction force.

\begin{table}
\begin{center}
\def~{\hphantom{0}}
  \begin{tabular}{rcccc}
        & $\overline{C}_{\mathrm{L}}$ & $\overline{C}_{\mathrm{T}}$ & $\overline{C}_{\mathrm{P}}$ & $\overline{\eta}$ \\[3pt]
       Rectangular~ & ~-0.302~  & ~1.038~ & ~9.017~ & ~11.512\%\\[1pt]
       Elliptical~  & ~-0.167~  & ~0.690~ & ~7.068~ & ~9.762\%\\[1pt]
       Triangular~  &  ~0.095~  & ~0.607~ & ~6.296~ & ~9.641\%\\[1pt]
  \end{tabular}
  \caption{{\bf Three-dimensional viscous simulation bulk performance metrics}. For all three fin planforms undergoing undulatory motion with $St=0.85$ at $d/c=0.28$.}
  \label{table:sim results}
  \end{center}
\end{table}

\begin{figure}
  \centerline{\includegraphics[width=1\textwidth]{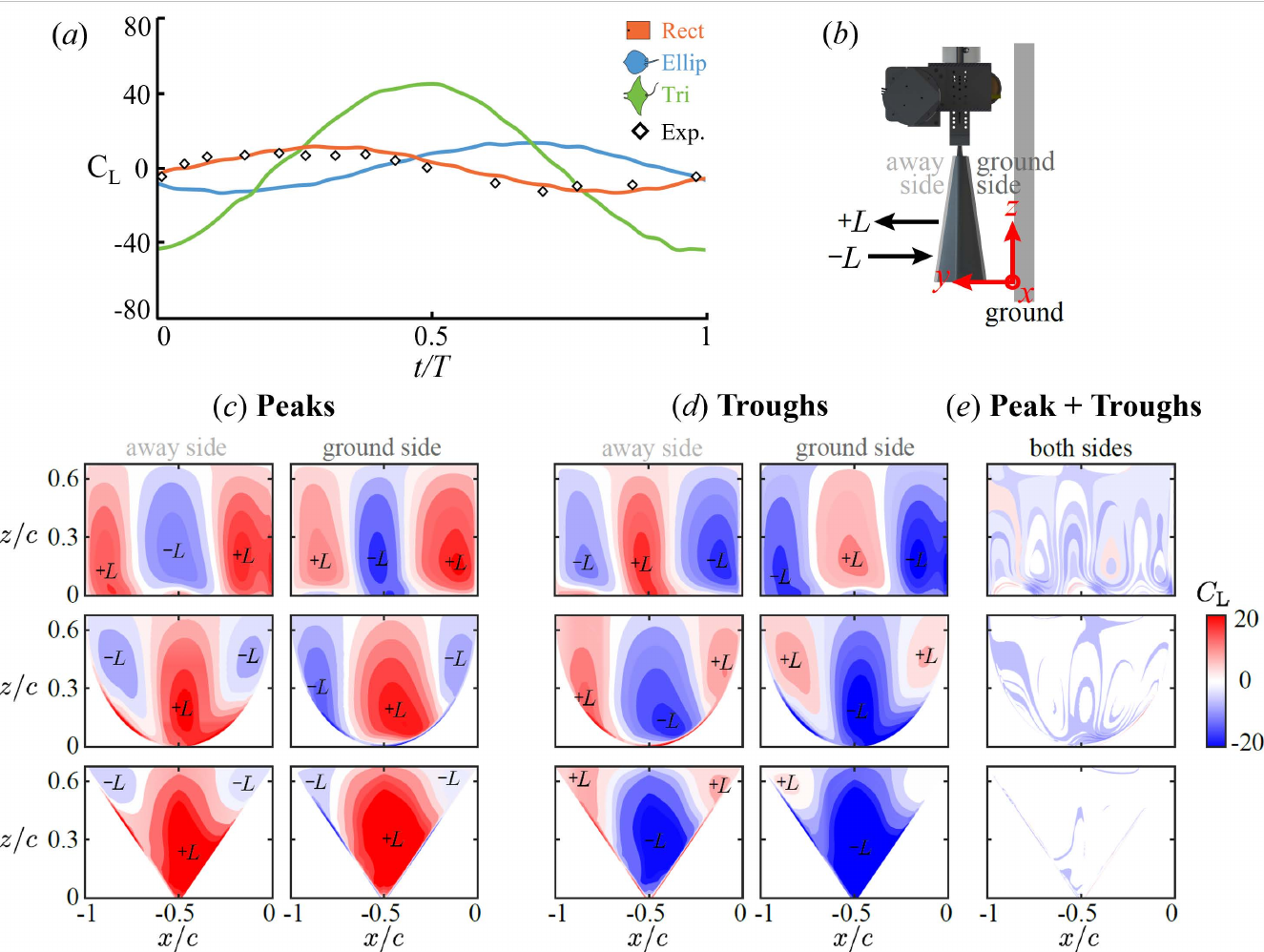}}
  \caption{{\bf Temporal and spatial variations in lift contributions for simulated undulatory motions}. (\textit{a}) Temporal lift coefficient for different fin shapes ($St= 0.85$, $d/c=0.28$, $k=4/3$); (\textit{b}) ``Away'' and ``ground'' side definitions; (\textit{c,d}) Gauge pressure distributions visualized over the surface of the fin at the peaks and troughs in (\textit{a}). The sign of pressure on the away side is flipped such that colour denotes contribution to lift: blue and red indicate a negative and positive contribution to lift, respectively; (\textit{e}) Summation of the four pressure distributions for each fin in (\textit{c,d}). Supplementary movies 1-3 show the time-evolving pressure contours at the mid-span of each fin.}
\label{fig:pressure}
\end{figure}

A key advantage of the simulations over the experiments is that we can consider temporally- and spatially-resolved contributions to lift. For example, the computed lift passes through one peak and one trough within an oscillation cycle (figure~\ref{fig:pressure}(\textit{a})), and we can consider the pressure distribution on both the fin's away side and ground side at this peak and trough (figure~\ref{fig:pressure}(\textit{c,d})). Zones of high and low pressure appear at local minima/maxima on the undulating fin surfaces. The negative lift in the trough tends to outweigh the positive lift in the peak, leading to a cumulatively negative lift, as shown by superpositions of peak and trough pressure fields (figure~\ref{fig:pressure}(\textit{e})). As the fin planform transitions from rectangular to elliptical to triangular, these superpositions reduce in intensity and coverage, leading to less suction for the more tapered planform.

As we explored the temporally- and spatially-resolved lift contributions, we discovered two additional noteworthy effects. First, we found that while the triangular fin had the lowest time-averaged lift coefficients, it had the highest peaks in lift coefficient (figure~\ref{fig:pressure}(\textit{a})). Second, we found that the lift of the rectangular fin was nearly 180-degrees out of phase compared to the lift of the elliptical and triangular fins (figure~\ref{fig:pressure}(\textit{a})). The pressure distributions offer explanations for both effects. At $t/T\approx0.5$, the rectangular, elliptical, and triangular fins all have lift coefficients that are negative, positive, then negative as $x/c$ goes from -1 to 0 (figure~\ref{fig:pressure}(\textit{c,d})). As the planform gets more tapered, the negative lift regions are reduced in size. This causes two things to happen: 1) the negative lift regions, which overpower the positive lift regions for the rectangular fin, are instead overpowered by those positive lift regions for the elliptical and triangular fins, causing a switch from a lift trough to a lift peak and thus accounting for the change in phase, and 2) the triangular fin ends up with little negative lift to offset the positive lift, resulting in it having the highest instantaneous lift coefficient. The same explanation with signs reversed holds for $t/T\approx 1$.

\subsection{Wake dynamics are influenced by fin planform and spanwise position}

To better understand the underlying flow physics governing fin performance, we used stereo particle image velocimetry (SPIV) to measure the unsteady wake dynamics for the same kinematics and planforms as the viscous simulations. To give a better intuition for ray-like wakes, we mirrored our three-dimensional isosurfaces across the root of the fin. Note that this assumes a plane of symmetry at the root and neglects body components between the two pectoral fins.

\begin{figure}
\centerline{\includegraphics[width=1\textwidth]{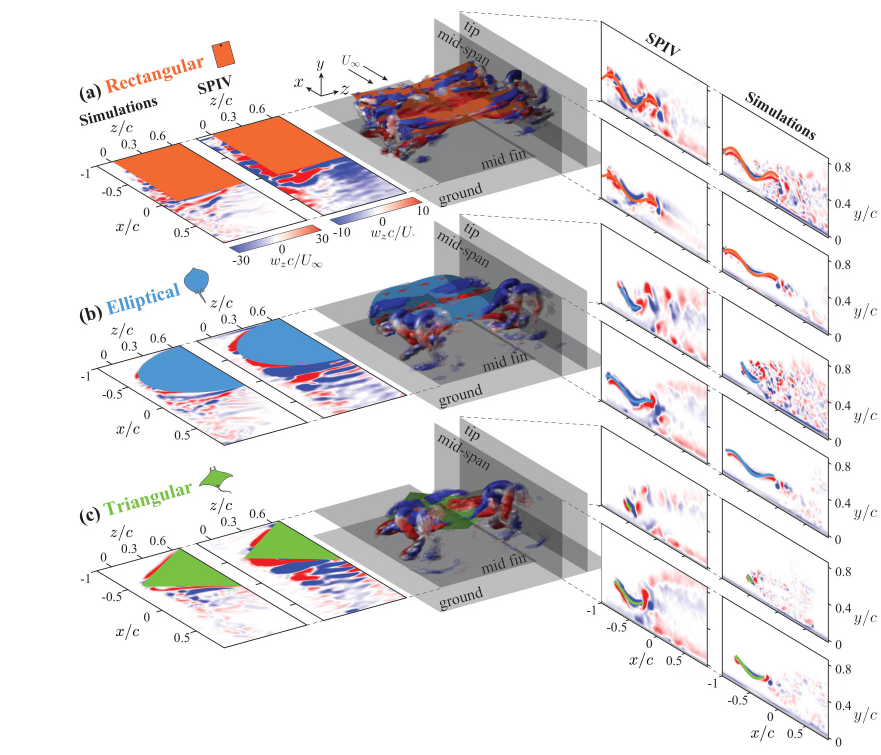}}
  \caption{{\bf Mirrored phase-averaged vorticity for undulatory motions ($d/c=0.28$, $St=0.85$, $k=4/3$, $t/T = 0.25$)}. (\textit{a}) Rectangular fin; (\textit{b}) Elliptical fin; (\textit{c}) Triangular fin. 3D plots show an isosurface of the Q-criterion ($Q=10\,\mathrm{s^{-2}}$) coloured by the normalized spanwise vorticity ($\omega_z c/U_{\infty}$). Insets show $x$-$y$ slices (mid-span and tip) and an $x$-$z$ slice (mid fin) of spanwise vorticity from SPIV and simulations. Supplementary movies 4-6 show all phases.}
\label{fig:vorticity3d}
\end{figure}

The iso-surfaces of the Q-criterion, together with vorticity slices $x$-$y$ and $x$-$z$, reveal several planform-dependent wake differences (figure~\ref{fig:vorticity3d}). One of the clearest effects is that the elliptical and triangular fins produce wakes that are wider than the rectangular fin, especially in the fin tip region, where pitching amplitude is maximized. The wake is not just wider but also bifurcated: vortices convect straight behind the rectangular fin, whereas they convect away from the neutral plane behind the elliptical fin, and even more so behind the triangular fin. Bifurcating momentum jets have been seen behind ray-like fins several times before---in PIV behind an oscillating elliptical fin \citep{dewey2012relationship}, in PIV and CFD around a soft triangular-winged robot \citep{Qing2024spontaneous}, and in manta-ray-inspired potential flow simulations \citep{fish2016hydrodynamic}. These studies all concluded that the bifurcating vortex stream was associated with the upstroke and downstroke producing vortex streets angled upward and downward.

\clearpage
\begin{figure}
  \centerline{\includegraphics[width=1\textwidth]{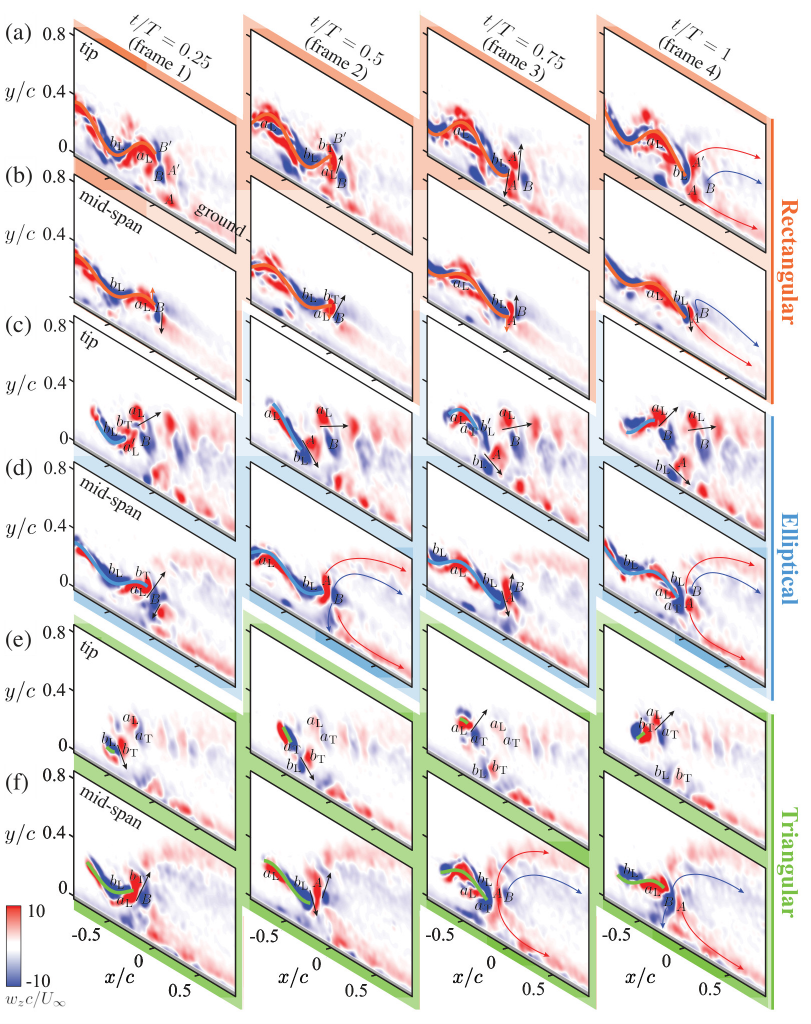}}
  \caption{{\bf Phase-averaged vorticity fields for undulatory fins at the tip and mid-span at four timesteps ($d/c=0.28$, $St=0.85$, $k=4/3$, $t/T = 0.25, 0.5,0.75, 1$)}. (\textit{a,b}) Rectangular fin; (\textit{c,d}) Elliptical fin; (\textit{e,f}) Triangular fin. Specifically, (\textit{a,c,e}) are tip slice and (\textit{b,d,f}) are mid-span slice of each fin. Black arrows denote induced velocities and coloured arrows indicate vortex trajectories (qualitative). Supplementary movies 7-12 show all phases at the tip and mid-span.}
\label{fig:vorticity_cycles}
\end{figure}
\clearpage

In addition to the width of the wake, the vortex topology also changes from mid-span to tip. At the mid-span, all three fin planforms produce a 2S wake. Leading edge vortices (LEVs) get trapped in the peaks and troughs of the undulating fin, where they advect with the wave speed until they join with trailing edge vortices (TEVs). Because the LEVs are locked into the phase of the undulation, they combine with like-signed TEVs and generate two vortices per cycle, i.e.~in a 2S wake. As the spanwise position moves from mid-span to tip, the wake changes. For the rectangular fin, wake vortices become stronger and less stable, but the overall 2S structure remains, at least near the trailing edge. For the triangular and elliptical fins, however, the 2S wake transitions into a 2P wake. With a shorter chord and fewer waves along the chord at the fin tip, the LEVs are no longer tied to the fin's wave speed and phase. Instead of combining with TEVs, they shed separately, resulting in two pairs of vortices per cycle, i.e.~a 2P wake. \citet{dewey2012relationship} also saw a transition from 2S to 2P along the span of an elliptical fin. Like us, they concluded that the difference could be explained by the phase offset between the LEVs and TEVs.

Viscous simulations reproduce many of these SPIV results. While it is difficult to confirm the 2S to 2P transition, the simulated wakes do show a wider reach of vorticity behind the elliptical and triangular fins, particularly with increasing spanwise position (figure~\ref{fig:vorticity3d}). The simulated wake structures have finer features, especially farther downstream after vortices have been tilted and stretched, but the near-fin vortex structures are more coherent and consistent with experiment. Furthermore, all three fin planforms give clear 2S wake structures in the mid-span plane, as in the experiments. The more complex and turbulent wake structures at the tip are typical of high-amplitude, high-$St$ pectoral fin wakes, both in numerical \citep{Dong2010computational} and experimental \citep{clark2006thrust} results.

\begin{figure}
  \centerline{\includegraphics[width=1\textwidth]{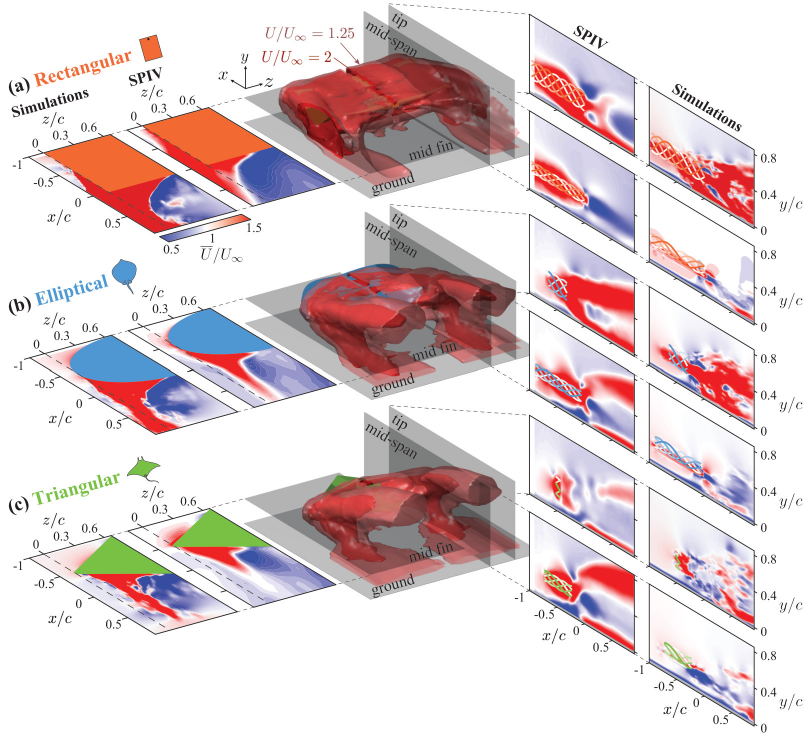}}
  \caption{{\bf Mirrored time-averaged streamwise flow speed normalized by free-stream velocity for the undulating fin ($d/c=0.28$, $St=0.85$, $k=4/3$)}. (\textit{a}) Rectangular fin; (\textit{b}) Elliptical fin; (\textit{c}) Triangular fin. 3D plots show two isosurfaces of normalized streamwise speed ($U/U_\infty=1.25$ and $U/U_\infty=2$). Insets show $x$-$y$ slices (mid-span and tip) and an $x$-$z$ slice (mid fin) of normalized streamwise speed from SPIV and simulations.}
  \vspace{2in}
\label{fig:mean vel}
\end{figure}

For insight into the time-evolving nature of the wake, we now consider four different timesteps of the mid-span and tip slices of vorticity (figure~\ref{fig:vorticity_cycles}). These time-resolved plots show how each undulation cycle results in one positive and one negative leading edge vortex, $a_\mathrm{L}$ and $b_\mathrm{L}$, and one positive and one negative trailing edge vortex, $a_\mathrm{T}$ and $b_\mathrm{T}$. In some cases, like-signed LEVs and TEVs combine into larger wake vortices, e.g.~$a_\mathrm{L}$ and $a_\mathrm{T}$ may combine into $A$. In other cases, the LEVs and TEVs stay distinct as they advect downstream. In some cases, vortices split downstream of the fin, e.g.~$a_\mathrm{L}$ may split into $a_\mathrm{L}$ and $a_\mathrm{L}'$, or $A$ may split into $A$ and $A'$. These variations in vortex evolution reinforce the idea that spanwise position and fin planform heavily influence the wake, despite all the SPIV being taken at the same $St$, $Re$, and $d/c$ values.

The time-resolved plots also reinforce the idea that the 2S-2P transition is governed by the phase offset between LEVs and TEVs. While triangular and elliptical fins both show a transition from 2S at the mid-span to 2P at the tip, the fins have slightly different LEV-TEV phase offsets at the tip, and thus slightly different formation processes for the 2P wake (figure~\ref{fig:vorticity_cycles}(\textit{c,e})). Consider first the triangular fin. Due to the limited chord at the tip plane, an LEV forms and sheds almost simultaneously. Each half-stroke, the LEV and TEV shed as a clean pair, consistent with the findings of \citet{dewey2012relationship,fish2016hydrodynamic,Qing2024spontaneous}. In contrast, the vortex pairing behind the elliptical fin is more complex. Because of the longer chord at the fin tip, and the resulting change in phase offset, the LEV arrives at a later time in the TEV shedding cycle. The LEV is split into two pieces: one piece ($a_\mathrm{L}$ or $b_\mathrm{L}$) forms a pair with the TEV, as in the triangular fin, but the other piece ($a_\mathrm{L}'$ or $b_\mathrm{L}'$) merges with the TEV from the subsequent cycle. The result is still a 2P wake, but the vortex pairing process is complicated by this splitting and recombination of the LEV. 

Lastly, the time-resolved plots also help to explain why the rectangular fin does not produce a 2P wake at the tip. Unlike the triangular and elliptical fin, whose chords decrease with spanwise position, the rectangular fin's chord is constant. Therefore, even at the tip, the LEV's motion is primarily tied to the wave speed and phase of the undulatory motion. As at the mid-span, the LEV combines cleanly with the TEV to generate two vortices per cycle (2S wake). Even though the rectangular fin produces a wider wake at the tip, the vortices are not bifurcating as they do behind the elliptical and triangular fins. There are, however, differences between mid-span and tip wakes for the rectangular fin. With the higher amplitude and three-dimensional effects at the tip, the combined vortices $A$ and $B$ are stronger and less stable, ultimately forming secondary vortices $A'$ and $B'$.

Time-averaged velocity fields (figure~\ref{fig:mean vel}) serve two functions: they reinforce some conclusions made from the vorticity plots, and they illustrate some new effects. For example, one of their most visible features is the bifurcated mean velocity jet behind the elliptical and triangular fins, reinforcing the bifurcation observed in the vorticity plots. However, they also show that the elliptical fin generates a higher-speed velocity jet than the triangular fin. Furthermore, they make it clear that the rectangular fin's velocity jet extends beyond the spanwise domain of the SPIV and is thus directed off-axis, consistent with the results of \cite{Neveln2013Undulating}. They also show that the bottom jet of the bifurcation flattens out against the ground. Unlike rigid foils, where the ground causes the entire wake to tilt upward and deform \citep{quinn2014unsteady}, the ground here essentially crops the wake vorticity field, precluding any vortex structures that would have been beneath the ground but leaving the rest of the wake field largely unchanged.

Another wake feature made clear by the time-averaged velocity fields is that the angles and spanwise positions of the momentum jets are planform-dependent (figure~\ref{fig:mean vel}, $x$-$z$ slices). For the rectangular fin, the jet originates at the fin tip and extends not straight back but into the fourth quadrant of the $x$-$z$ plane. \cite{Neveln2013Undulating} observed this same effect in PIV on a rectangular-shaped undulating fin. For the elliptical and triangular fins, the momentum jets originate not at the fin tip but between the mid-span and the fin tip. This positioning suggests that the elliptical and triangular fins generate the majority of their thrust far from the root but not all the way at the fin tip. Presumably there is a tradeoff between an increasing amplitude and a decreasing local chord, resulting in a local peak along the span. The positioning also agrees with the findings of \cite{fish2016hydrodynamic}, whose potential flow simulations suggested that for a triangular manta-ray fin, the bottom $32\%$ (but not the tip) played the most important role in thrust generation. Our simulations exhibit the same planform-dependent repositioning of the momentum jet (figure~\ref{fig:mean vel}, $x$-$z$ slices), suggesting that this is a robust effect.

\section{Discussion}

\subsection{Local wavenumber and local Strouhal number}

We propose that many of the wake effects we observed can be better understood by considering the \emph{local} wavenumber and Strouhal number. Even with a fixed wavenumber at the fin root, the number of waves on the fin changes with spanwise location. We therefore propose a \emph{local} wavenumber $k_{\text{z}}=c(z)/\lambda$, where $c(z)$ is the $z$-dependent chord. For example, say $k=4/3$ based on the chord length at the root, i.e.~$k=c(s)/\lambda=4/3$. For the rectangular fin, whose chord is constant ($c(z)=c(s)$), the fin contains $4/3$ of a wave all the way to the fin tip, but for the triangular and elliptical fins, whose chords decrease towards the tip, the fin will contain fewer waves closer to the tip. At the mid-span of the triangular fin, the local wavenumber will have dropped from $4/3$ ($1.33$) to $2.1/3$ ($0.70$), and by the fin tip it will have dropped to 0.13 (table~\ref{table:local k}). As a result, the elliptical and triangular fins---even if undulating at the root---may produce $x$-$z$ motions that are effectively oscillatory at the fin tip. A similar approach can be used to define a local Strouhal number $St(z)=f a(z) /U_\infty$, where $a(z)$ is the $z$-dependent peak-to-peak amplitude of the fin motion. Because $St(z)$ uses the full peak-to-peak amplitude rather than $a_\mathrm{tip}/2$, its value at the tip is roughly twice the global $St$ (table~\ref{table:local k}). 

\begin{table}
  \begin{center}
\def~{\hphantom{0}}
  \begin{tabular}{rcccc}
       & \multicolumn{3}{c}{$k_{\text{local}}$~~~} \\ \cline{2-4}\\[-1em]
       & root~ & mid-span & ~tip  \\[3pt]
       Rectangular~~ & 4/3 (1.33)~ & ~4/3 (1.33)~   & ~4/3 (1.33)\\[1pt]
       Elliptical~~  & 4/3 (1.33)~ & ~3.39/3 (1.13)~ & ~1.29/3 (0.43)\\[1pt]
       Triangular~~  & 4/3 (1.33)~ & ~2.1/3 (0.70)~  & ~0.39/3 (0.13) \\[15pt]
    & \multicolumn{3}{c}{$St_{\text{local}}$~~~} \\ \cline{2-4}\\[-1em]
       & root~ & mid-span & ~tip  \\[3pt]
       All planforms~~ & 0.2~ & ~0.92~ & ~1.64 \\
  \end{tabular}

  \caption{{\bf Local wavenumber and local Strouhal number}. Values of $k_{\text{z}}$ and $St(z)$ at the root, mid-span and tip of the rectangular, elliptical, and triangular fins ($k=4/3$, $St=0.85$).}
  \label{table:local k}
  \end{center}
\end{table}

\begin{figure}
\centerline{\includegraphics[width=1\textwidth]{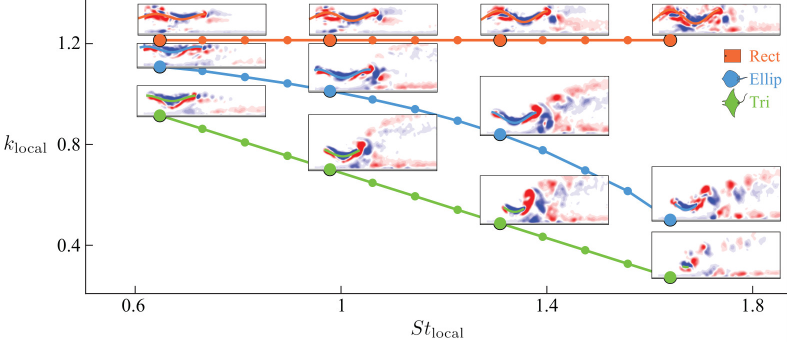}}
  \caption{{\bf Normalized spanwise vorticity as a function of local wavenumber and Strouhal number ($d/c=0.28$, $St=0.85$, $k=4/3$, $t/T=0.25$)}. Vorticity fields are taken at spanwise positions corresponding to the local wavenumber and Strouhal number indicated by the enlarged circles.}
\label{fig:local k-st}
\end{figure}

Considering local wavenumber and Strouhal number helps to explain the differences between the wake at the mid-span and the wake at the fin tip. The transition from a non-bifurcated 2S wake to a bifurcated 2P wake depends on wavenumber and Strouhal number \citep{dewey2012relationship}. Perhaps at each spanwise location of a three-dimensional fin, the local wake is largely a function of local wavenumber $k(z)$ and Strouhal number $St(z)$. Figure~\ref{fig:local k-st} tests this hypothesis by plotting snapshots of wake vorticity at various spanwise positions (and therefore at various $k(z)$-$St(z)$ combinations). While three-dimensional effects are still present, many wake structures vary smoothly with $k(z)$ and $St(z)$. Increasing $St(z)$ leads to stronger wake vortices that are more prone to breakup; increasing $k(z)$ causes wakes to transition from 2P to 2S and become less prone to bifurcation. This framework helps to explain the lack of bifurcation at the rectangular fin's tip (figure~\ref{fig:mean vel}(\textit{a})), where the local wavenumber remains high.

\subsection{Implications for rays and ray-like robots}

Our results suggest that efficiency is wavenumber-dependent and planform-dependent and is mostly unaffected by ground proximity. In terms of efficiency, higher Strouhal numbers were preferred when the fin was undulating versus oscillating and when the fin was elliptical versus triangular. Specifically, for oscillatory motions ($k=2/3$), the elliptical and triangular fins achieved peak efficiencies at intermediate Strouhal number $St=0.38$ and $St=0.28$ ($f$ = 2.0$\,$Hz and 1.5$\,$Hz), consistent with the finding published by \citet{Taylor2003flying}. For undulatory motions ($k=4/3$), those fins achieved peak efficiencies at high Strouhal number $St=0.80$ and $St=0.75$ ($f$ = 4.25$\,$Hz and 4$\,$Hz) (figure~\ref{fig:forcepowereff}(\textit{e,f})). These results align with real rays, where more oscillatory triangular fins---such as those of manta, butterfly, and cownose rays---are often associated with slower fin-beat frequencies and higher speeds \citep{rosenberger2001pectoral,schaefer2005batoid,lauderraysbio,Rosenberge2000raysbio}. For example, the frequency at which efficiency peaked for the triangular fin aligns with typical frequencies of the oscillatory smooth butterfly ray (\textit{Gymnura micrura}, $k\approx0.6$, $f\approx1.3\,$Hz), and the frequency for the elliptical fin aligns with the undulatory Atlantic guitarfish (\textit{Rhinobatos lentiginosus}, $k\approx 1.2$, $f\approx 4.2\,\mathrm{Hz}$) \citep{rosenberger2001pectoral}.

Near the ground, our results suggest subtle but measurable effects of wavenumber and planform on thrust and efficiency. First, we found a considerable drop in thrust and efficiency near the ground---all the way to zero at the closest approach---for the oscillating triangular fin (figure~\ref{fig:forcepowereff}(\textit{e})). This is the first time that a near-ground thrust penalty has been observed experimentally, though it closely resembles the thrust decrease observed in simulations of a near-ground flexible plate with $k=0.7$ \citep{sierra2018thrustpenalty}. By comparison, the elliptical fin experienced no change in efficiency near the ground. However, it did experience a boost in thrust for both oscillatory and undulatory motions (figure~\ref{fig:forcepowereff}(\textit{a,b})), so while its efficiency is unchanged, it could theoretically accelerate faster near the ground. In addition, the triangular fin does not produce a velocity jet directly behind the tip of the fin (figure~\ref{fig:mean vel}(\textit{c})), which is consistent with the results published by \citet{fish2016hydrodynamic}. This could also help explain the reduced tip vortices associated with high-aspect-ratio fins \citep{webb1990locomotion,fontanella2013two}. 

Wavenumber and planform also considerably affected the near-ground behaviour of lift forces. In terms of net lift, oscillatory motion produced more of a suction force (negative lift) than undulatory motion, and triangular fin produced less of a suction force than the rectangular fin. In terms of instantaneous lift, it was the reverse: the triangular fin produced the highest peak lift coefficient, followed by the elliptical fin, followed by the rectangular fin. Together, these results offer potential rationales for choosing one planform and wavenumber over another near the ground. If high efficiency or high acceleration were desired near the ground, an undulating elliptical fin may be preferred over an oscillating triangular fin. If a near-ground suction force were to be avoided, an undulatory high-aspect-ratio fin may be preferred. If high instantaneous lift (and therefore a high centre of mass oscillation) were to be avoided, a lower-aspect-ratio fin may be preferred. Perhaps some of these effects could help explain why bottom-dwelling stingrays, such as southern, Atlantic, and bluespotted ribbontail rays, tend to undulate rounded pectoral fins \citep{rosenberger2001pectoral,schaefer2005batoid,lauderraysbio,Rosenberge2000raysbio}.

\section{Concluding Remarks}
This study examines how fin morphology, kinematics, and ground proximity interact to determine the hydrodynamic performance of stingray-inspired propulsion. We employed a ray-inspired robotic platform capable of generating oscillatory and undulatory motions across three bio-inspired planforms (rectangular, elliptical, and triangular), complemented by three-dimensional viscous flow simulations and stereoscopic PIV. This combined experimental--numerical framework enabled isolation of the coupled effects of morphology, kinematics, and boundary proximity on thrust, lift, power consumption, and wake structure. 

Our first question was how fin wavenumber, frequency, and ground proximity influence hydrodynamic performance and wake structure. Wavenumber had a strong effect on force production: oscillatory motions ($k=2/3$) produced considerably more thrust per unit area than undulatory motions ($k=4/3$), and they also produced stronger negative lift, that is, a stronger suction towards the ground. Frequency governed efficiency: for every fin, efficiency rose steeply with Strouhal number and then plateaued or declined, so that each fin had a preferred Strouhal number. Ground proximity had the subtlest effect of the three. It generally enhanced thrust at high Strouhal numbers and strengthened the suction force, but it left efficiency nearly unchanged, because gains in thrust were offset by proportional increases in power. The ground also left the wake largely intact: rather than tilting and deforming the vortex field, as reported for rigid foils, it cropped the structures that would otherwise have formed below the boundary. In the undulatory cases we imaged, all three planforms shed a 2S wake near the mid-span, and their wakes became stronger and more three-dimensional towards the tip, where the local Strouhal number is largest.

Our second question was how these effects are modulated by fin planform. Planform mattered most when the fins oscillated: rectangular fins then generated the largest thrust and suction forces per unit area, triangular fins the smallest, and elliptical fins fell in between, whereas the thrust curves of the three planforms nearly collapsed when the fins undulated. Planform also selected the efficient gait: the elliptical fin was the most efficient planform when undulating, the rectangular fin was more efficient when oscillating than when undulating, and the triangular fin reached its peak efficiency at a lower Strouhal number and, when oscillating, was the only fin whose thrust and efficiency dropped near the ground. Increasing taper monotonically weakened the time-averaged suction force---in the simulations, the triangular fin's lift even became positive---while reversing the ordering of the instantaneous lift peaks. Temporally and spatially resolved pressure fields show why: taper shrinks the extent and intensity of the negative-lift regions that dominate the cycle. Taper likewise reorganized the wake, producing wider, bifurcating wakes, a 2S-to-2P transition towards the tip, and momentum jets that originate between the mid-span and the tip rather than at the tip itself. This wake reorganization follows naturally from the local wavenumber, which decreases along the span of a tapered fin, so that a fin undulating at its root is effectively oscillating at its tip.

From a broader perspective, the results suggest that morphology--kinematics coupling plays an important role in determining propulsion strategies near boundaries. Configurations that reduce suction forces while maintaining thrust may be advantageous for benthic locomotion, whereas configurations that maximize thrust production may be more suitable for open-water swimming where boundary effects are absent. For engineering applications, these findings indicate that bio-inspired underwater vehicles operating near surfaces may achieve improved performance through coordinated selection of planform and kinematics.

It is important to note that this study considers a prescribed range of Reynolds numbers, kinematics and material properties. Variations in structural compliance, asynchronous deformation patterns, or broader Strouhal number regimes may substantially alter the hydrodynamic interactions observed here. Future work should therefore extend the present framework to include adaptive kinematics, compliant fin dynamics and more complex boundary conditions to better characterise the parameter space of near-ground propulsion.

Overall, the present results demonstrate that fin morphology, kinematics and ground proximity interact in non-trivial ways to shape propulsion performance and wake dynamics. The dataset and physical interpretations developed here provide a foundation for future studies of boundary-affected swimming and for the design of bio-inspired propulsors operating in confined or near-wall environments.


\backsection[Acknowledgments]{The authors would like to acknowledge Dr. Qiang Zhong and Yicong Fu on their contributions towards ideation and design in the early stage of this work.}

\backsection[Funding]{This work was supported by the National Science Foundation (grant 2040351, Program Manager: Ron Joslin; D.B.Q.), the Office of Naval Research MURI programme (grant N00014-22-1-2616, Program Manager: Bob Brizzolara; D.B.Q., H.D.), and the Link Foundation Ocean Engineering and Instrumentation Fellowship (L.L.).}

\backsection[Declaration of interests] {The authors report no conflict of interest.}

\backsection[Data availability statement]{The data that support the findings of this study are openly available in University of Virginia Dataverse at https://doi.org/10.18130/V3/UL6CJE.}

\backsection[Author ORCIDs]{\\Leo Liu, https://orcid.org/0000-0002-6488-6782; \\Yuanhang Zhu, https://orcid.org/0000-0002-2080-1142; \\Zihao Huang, https://orcid.org/0009-0000-3304-0138; \\Haibo Dong, https://orcid.org/0000-0001-7823-7014; \\Daniel Quinn, https://orcid.org/0000-0002-5835-5221.}


\bibliographystyle{jfm}
\bibliography{jfm}
\end{document}